\documentclass[prx,epsf,showpacs,twocolumn,superscriptaddress,nofootinbib]{revtex4-2}

\usepackage[pdftex]{graphicx}
\usepackage{dcolumn}
\usepackage{bm}
\usepackage{epsfig}
\usepackage{latexsym}
\usepackage{amsmath}
\usepackage{amsfonts}
\usepackage[position=top,caption=false,singlelinecheck=off, justification=raggedright]{subfig}
\usepackage{color}
\usepackage{array}
\usepackage{braket}
\usepackage{bbold}
\usepackage{dsfont}
\usepackage{mathrsfs}
\usepackage{hyperref}
\usepackage{physics}
\usepackage{soul}
\hypersetup{
    colorlinks,
    citecolor=blue,
    filecolor=red,
    linkcolor=magenta,
    urlcolor=blue
}

\newcommand{\<}{\langle}

\renewcommand{\>}{\rangle}
\renewcommand{\(}{\left(}
\renewcommand{\)}{\right)}

\usepackage[dvipsnames]{xcolor}

\makeatletter
\DeclareFontFamily{OMX}{MnSymbolE}{}
\DeclareSymbolFont{MnLargeSymbols}{OMX}{MnSymbolE}{m}{n}
\SetSymbolFont{MnLargeSymbols}{bold}{OMX}{MnSymbolE}{b}{n}
\DeclareFontShape{OMX}{MnSymbolE}{m}{n}{
    <-6>  MnSymbolE5
   <6-7>  MnSymbolE6
   <7-8>  MnSymbolE7
   <8-9>  MnSymbolE8
   <9-10> MnSymbolE9
  <10-12> MnSymbolE10
  <12->   MnSymbolE12
}{}
\DeclareFontShape{OMX}{MnSymbolE}{b}{n}{
    <-6>  MnSymbolE-Bold5
   <6-7>  MnSymbolE-Bold6
   <7-8>  MnSymbolE-Bold7
   <8-9>  MnSymbolE-Bold8
   <9-10> MnSymbolE-Bold9
  <10-12> MnSymbolE-Bold10
  <12->   MnSymbolE-Bold12
}{}

\let\llangle\@undefined
\let\rrangle\@undefined
\DeclareMathDelimiter{\llangle}{\mathopen}{MnLargeSymbols}{'164}{MnLargeSymbols}{'164}
\DeclareMathDelimiter{\rrangle}{\mathclose}{MnLargeSymbols}{'171}{MnLargeSymbols}{'171}

\newcommand{\fref}[1]{Fig.~\ref{#1}}

\newcommand{\twoD}{2+1$D$}
\newcommand{\threeD}{3+1$D$}

\begin{document}

\title{Quantum simulation of monopole dynamics in three-dimensional spin ice}

\author{J. Boesl}
\thanks{These authors contributed equally.}
\affiliation{Technical University of Munich, TUM School of Natural Sciences, Physics Department, 85748 Garching, Germany}
\affiliation{Munich Center for Quantum Science and Technology (MCQST), Schellingstr. 4, 80799 M\"unchen, Germany}

\author{R. Flores-Calder\'{o}n} \thanks{These authors contributed equally.}
\affiliation{Technical University of Munich, TUM School of Natural Sciences, Physics Department, 85748 Garching, Germany}
\affiliation{Munich Center for Quantum Science and Technology (MCQST), Schellingstr. 4, 80799 M\"unchen, Germany}

\author{E. Chertkov}
\thanks{These authors contributed equally.}
\affiliation{Quantinuum, 303 S. Technology Ct., Broomfield, Colorado 80021, USA}

\author{D. Hayes}
\affiliation{Quantinuum, 303 S. Technology Ct., Broomfield, Colorado 80021, USA}

\author{H. Dreyer}
\affiliation{Quantinuum, Leopoldstrasse 180, 80804 Munich, Germany}

\author{A. C. Potter}
\affiliation{Quantinuum, 303 S. Technology Ct., Broomfield, Colorado 80021, USA}

\author{M. Knap}
\email{michael.knap@ph.tum.de}
\affiliation{Technical University of Munich, TUM School of Natural Sciences, Physics Department, 85748 Garching, Germany}
\affiliation{Munich Center for Quantum Science and Technology (MCQST), Schellingstr. 4, 80799 M\"unchen, Germany}

\author{F. Pollmann}
\email{frank.pollmann@tum.de}
\affiliation{Technical University of Munich, TUM School of Natural Sciences, Physics Department, 85748 Garching, Germany}
\affiliation{Munich Center for Quantum Science and Technology (MCQST), Schellingstr. 4, 80799 M\"unchen, Germany}

\author{M. Foss-Feig}
\email{michael.feig@quantinuum.com}
\affiliation{Quantinuum, 303 S. Technology Ct., Broomfield, Colorado 80021, USA}

\begin{abstract}
The apparent lack of isolated magnetic monopoles in nature is a long-standing mystery: Electrodynamics allows for their existence, and even a single monopole would explain the observed quantization of electric charge, yet many attempts to find them have been unsuccessful. However, monopoles can exist as \textit{emergent quasiparticles} in frustrated quantum magnets known as spin ice, and while individual monopoles have not been directly observed in these materials, there is strong indirect evidence for their presence.  Here, we use the Helios 98-qubit trapped-ion quantum computer to simulate spin ice on a three-dimensional pyrochlore lattice, controllably preparing emergent monopoles and visualizing their dynamics. By tuning the Hamiltonian and the initial temperature, we use injected monopoles to probe the energetic and entropic mechanisms that drive a transition between confinement and deconfinement in the emergent $U(1)$ lattice gauge theory. Adapting a monopole detection experiment carried out at Stanford, we measure the magnetic flux through a plane after a quench into the deconfined phase. The $U(1)$ gauge structure and associated Gauss' law connects the fluctuations of this flux to fluctuations of charge density, heralding the presence of unbound monopoles. These results establish quantum computers as a platform for studying the dynamics of emergent gauge theories in three dimensions.

\end{abstract}

\maketitle

Electrically charged particles are ubiquitous in nature. By contrast, fundamental magnetic charges have long been sought after: Their existence would resolve a striking asymmetry of electrodynamics, and Dirac argued that they would naturally explain the quantization condition observed for electric charges~\cite{Dirac1931}.
However, no conclusive evidence has been found by experiments searching for fundamental monopoles~\cite{Preskill1984,Milton2006,Mitsou2026}.
Condensed matter physics offers a complementary perspective, where magnetic monopoles arise as \emph{emergent} excitations in the low-energy physics~\cite{Castelnovo2008,Castelnovo2012}.
The prime example is spin ice: in rare-earth compounds such as $\text{Dy}_2\text{Ti}_2\text{O}_7$ and $\text{Ho}_2\text{Ti}_2\text{O}_7$, strong crystal fields and ferromagnetic dipolar interactions lead to an effective antiferromagnetic Ising model on the three-dimensional pyrochlore lattice~\cite{Anderson1956,Harris1997SpinIce,Ramirez1999Entropy,denHertog2000,Bramwell2001}. States of minimal energy with respect to the frustrated Ising interaction fulfill an ``ice rule'' in every tetrahedron, with two spins pointing in and two out. Interpreting the spins as magnetic field vectors, the ice rule can be understood as a discretized Gauss' law in the absence of charge, and local spin configurations that violate the ice rule can be described as magnetic monopoles \cite{Castelnovo2008,Jaubert2009,Morris2009DiracStrings}. 
This theoretical approach to spin ice in terms of a $U(1)$ gauge structure connects the behavior of quantum materials to gauge theories that describe fundamental forces in particle physics~\cite{Wegner1971,Wilson1974,Kogut1979,Hermele2004,Henley2010}.

The emergence of continuous gauge structures from simple spin models provides an elegant means to simulate gauge theories on quantum processors without the overhead of directly encoding gauge bosons into qubit registers.
Such quantum simulations hold promise to resolve longstanding mysteries about the phase diagrams of gauge theories, and the existence and nature of confinement and symmetry breaking phase transitions~\cite{bauer2023quantum}.
En route to these goals, quantum simulators and processors afford new ways to directly visualize dynamics of gauge charges and confinement. These capabilities were recently demonstrated for $U(1)$ lattice gauge theories in two spatial dimensions (\twoD)~\cite{King2021QubitSpinIce, GonzalezCuadra2025,Haghshenas2026,Karch2026,Geim2026, osborne_large-scale_2025, joshi2026, giergiel2026quantumcoherent}. However, \twoD{} $U(1)$ gauge theories are expected to have qualitatively different phase diagrams and properties compared to familiar electromagnetism. In particular, in \twoD{} quantum fluctuations inevitably lead to confinement due to an instability mechanism first elucidated by Polyakov~\cite{Polyakov1977,Rokhsar1988,Fradkin1990}. A genuine deconfined phase of $U(1)$ lattice gauge theory can only arise in three spatial dimensions.

\begin{figure*}[t]
\centering
\includegraphics[width=2.04\columnwidth]{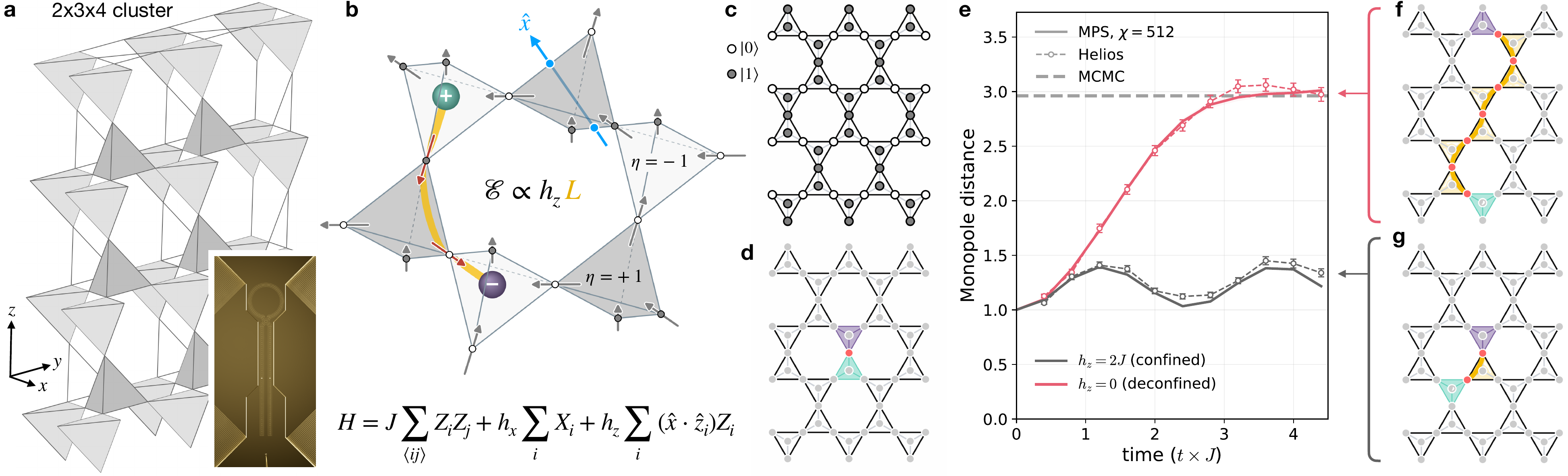}
\caption{{\bf Quantum simulations of spin ice on the pyrochlore lattice.} (a) An $(L_x,L_y,L_z) = (2,3,4)$ section of 3D pyrochlore lattice containing 96 lattice sites is simulated on the Helios quantum computer (though not shown, we use periodic boundary conditions). (b) The lattice is formed of corner sharing tetrahedra arranged in hexagonal rings.  At temperatures well below the spin exchange scale $J$ the system obeys an ``ice rule'' that every tetrahedron has two spins pointing in and two pointing out, which minimizes the antiferromagnetic interactions  and represents a discretized Gauss law of an emergent $U(1)$ lattice gauge theory. Local violations of the ice rule can be interpreted as magnetic monopoles, which are connected by flux lines of flipped spins (yellow string). A transverse field $h_x$ generates monopole motion. An applied field $h_z>0$ picks out the unique classical ground state (at $h_x=0$) illustrated in (b), which in any kagome plane has the stripe structure shown in (c). Because every spin flip raises the energy by $2h_z/\sqrt{3}$, a monopole pair (once created) can only separate at the expense of an energy cost $\propto h_z L$ that is proportional to the length $L$ of the string connecting them, giving rise to a finite string tension. After injecting a single monopole pair in the 3D lattice and setting $h_x=0.4J$ (d), the presence or absence of a string tension causes the monopoles to either oscillate in a confining potential ($h_z=  2J$) or drift apart ($h_z = 0$), eventually saturating due to the finite system size at a value that agrees with Markov Chain Monte Carlo (MCMC) simulations (e). Typical late time monopole configurations are shown in (f,g) for the two cases.
\label{fig:setup}}
\end{figure*}

In this work, we take a first step towards realizing such a stable $U(1)$ lattice gauge theory: We use Quantinuum's 98-qubit Helios \cite{Ransford2026} quantum processor [\fref{fig:setup}(a) inset]  to simulate the dynamics of monopole excitations in three-dimensional pyrochlore spin ice, where a $U(1)$ Gauss law emerges at low energies from frustrated antiferromagnetic interactions.
Increased qubit numbers and the high connectivity of trapped-ion devices make it possible to simulate three-dimensional models with emergent gauge structure.
The Hamiltonian on the pyrochlore lattice, which consists of corner-sharing tetrahedra, is given by

\begin{figure}[t]
\centering
\includegraphics[width=1.00\columnwidth]{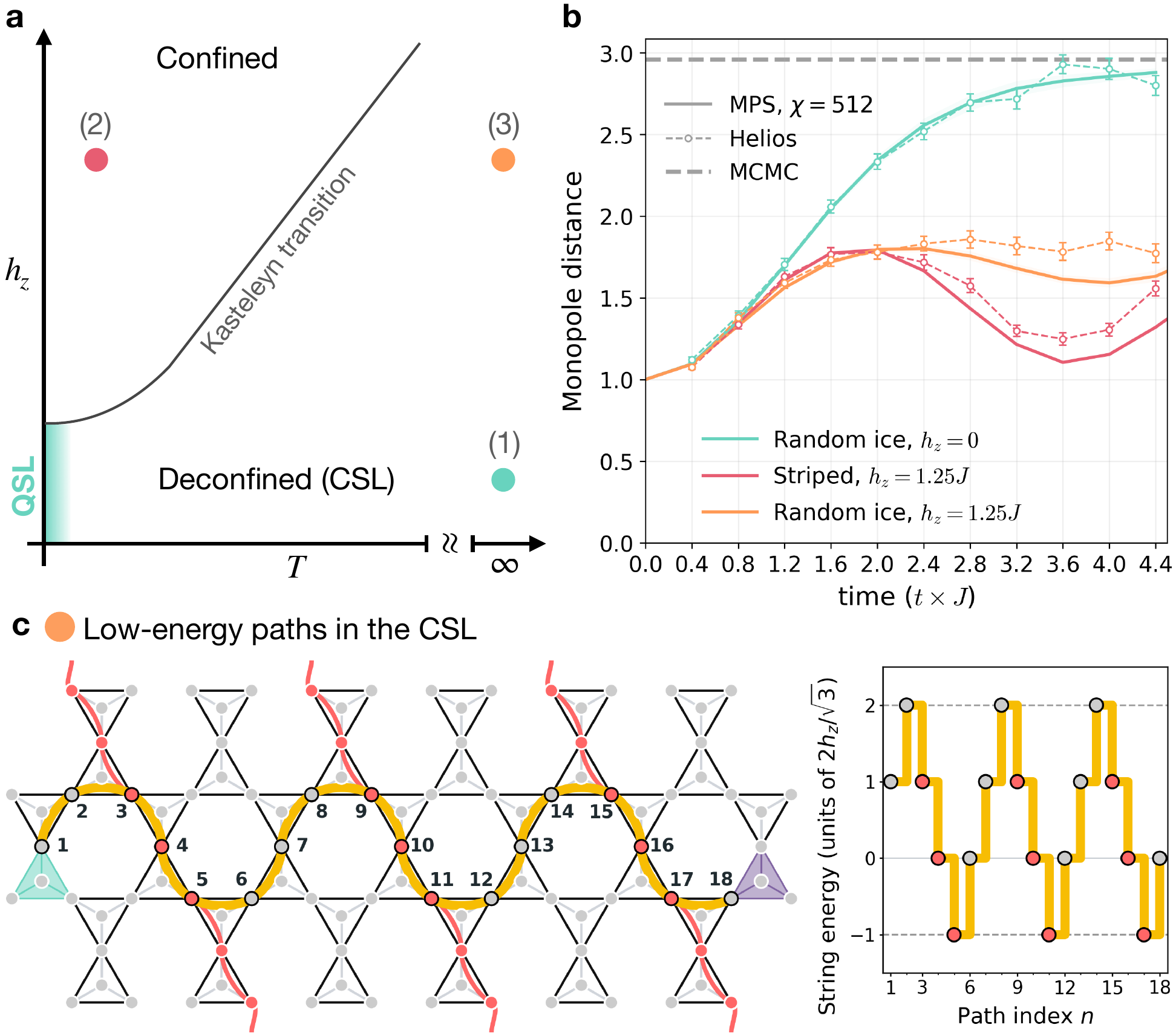}
\caption{
{\bf Phase diagram and entropic deconfinement.}
(a) Schematic phase diagram in the limit of strictly enforced ice rule (large $J$). At energy densities above the ring-exchange scale [below which a Quantum Spin Liquid (QSL) phase emerges at sufficiently small confining field], a Kasteleyn transition separates a confined phase from a deconfined classical spin liquid (CSL). (b) An injected monopole pair in ice-rule enforced initial states can move coherently via the transverse field, and its dynamics probes the thermal phase diagram. At $h_z=0$ and temperatures much larger than the ring-exchange scale (1, turquois) injected monopoles deconfine. At large confining field (2, red) the background freezes into the striped state shown in \fref{fig:setup}(b,c); magnetic flux lines cost energy and the monopoles oscillate in a confining potential. Raising the temperature to cross the Kasteleyn transition (2, orange), string defects proliferate, opening low-energy transport paths (c).
\label{fig:phase_diagram}}
\end{figure}
\begin{equation}
    H = J\sum_{\langle i, j\rangle} Z_i Z_j + h_x \sum_i X_i + h_z \sum_i (\hat x \cdot \hat z_i) Z_i,
    \label{eq:Hamiltonian}
\end{equation}
where $Z_i$ and $X_i$ are Pauli operators for the qubit on vertex $i$ of the pyrochlore lattice. This lattice is visualized in Fig.~\ref{fig:setup}(a); its unit cell consists of four qubits arranged in a tetrahedron. We typically consider a $2 \times 3 \times 4$ unit cell cluster with a total of 96 qubits and periodic boundary conditions, enabled by the all-to-all connectivity of the platform~\cite{Ransford2026}. In materials such as $\text{Dy}_2\text{Ti}_2\text{O}_7$, crystal-field anisotropies constrain the local magnetic moments on the vertices $i$ to Ising degrees of freedom (encoded in qubits) in directions $\hat z_i$ which connect the centers of the two adjacent tetrahedra~\cite{Hertog-Gingras2000}. 
The coupling between neighboring qubits is antiferromagnetic, $J>0$.
A transverse field with strength $h_x$ allows quantum fluctuations, and a longitudinal field with strength $h_z$ captures the effect of an external magnetic field in direction $\hat x$. For $h_x = h_z = 0$, the Hamiltonian (\ref{eq:Hamiltonian}) reduces to the classical pyrochlore spin ice Hamiltonian. The antiferromagnetic Ising interactions are frustrated as the pyrochlore lattice is not bipartite. The classical ground state manifold is spanned by an exponential number of ``ice states" 
for which every tetrahedron has two spins pointing in and two spins pointing out [see Fig.~\ref{fig:setup}(b)].

Each Ising degree of freedom can be interpreted as a unit of flux of an emergent magnetic field $\mathbf{B}$ flowing between the two neighboring tetrahedra, with the direction set by the orientation of the spin. Defining
\begin{equation}
    \quad \frac{\eta_a}{2}\sum_{i \in a} Z_i = Q_a,
    \label{eq:IceRule}
\end{equation}
where the sum runs over the four qubits on the vertices of a tetrahedron and $\eta_a=\pm 1$ is a sublattice-dependent sign \cite{Hermele2004,Castelnovo2008} [\fref{fig:setup}(b)], we can interpret $Q_a$ as the magnetic charge on the associated tetrahedron. Equation \eqref{eq:IceRule} can then be understood as a discrete lattice-divergence analog of the standard (magnetic) Gauss' law $\nabla \cdot \mathbf{B}=Q_a$ for continuum electrodynamics. The Ising interaction on a single tetrahedron can be rewritten (up to a constant) as $\sum_{\langle i,j\rangle} Z_iZ_j = \frac{1}{2}\sum_a Q_a^2$. The ice rule (minimization of the Ising energy on a tetrahedron) is therefore a restatement of Gauss' law in the absence of charge ($\nabla \cdot \mathbf{B}=0$).

Violations of the ice rule ($Q_a \neq 0$) can be interpreted as emergent magnetic monopoles with magnetic charge $Q_a$. 
The monopoles are centered in the tetrahedra and constitute sources and drains of the magnetic field $\mathbf B$~\cite{Castelnovo2008}.
For example, flipping a single qubit on an ice state creates a pair of monopoles on the two tetrahedra $a$ and $b$ that share it. The monopoles carry opposite charge $Q_a = -Q_b$ and cost energy $E = 2J$ each.
Applying further $X_i$ operators on adjacent qubits moves these two excitations apart, creating a string of flipped qubits connecting them [Fig.~\ref{fig:setup} (b)], interpreted as a magnetic flux line in the gauge theory language.
In the presence of a small transverse field $h_x\ll J$, to lowest order in $h_x/J$ the coherent monopole motion generated by such spin flips dominates the dynamics. For $h_z=0$ it costs no energy to separate them, and they behave as deconfined excitations.

A longitudinal field, $h_z \neq 0$, distinguishes different ice-rule satisfying states, and energetically favors spin configurations  aligned with the $\hat x$ direction.
Specifically choosing the $h_z$-field to be along $\hat x$ as in Fig.~\ref{fig:setup}(b) leads to a staggered on-site potential $\frac{h_z}{\sqrt{3}} \sum_i (-1)^{n_i} Z_i$ which favors the striped spin configuration shown, see also \fref{fig:setup}(c). 
This striped state fulfills the ice rule and is the unique ground state of the classical problem with $h_z >0$~\cite{Harris1997SpinIce,jaubert_three-dimensional_2008}. 
Adding an extra flux string to this state costs energy $2h_z/\sqrt{3}$ per unit length, imbuing the string with a tension that tends to linearly confine the monopoles.

In order to probe these two distinct regimes on the trapped ion quantum computer, we initialize the qubits in the stripe state and create a monopole pair by a local spin flip [Fig.~\ref{fig:setup}~(d)]. Subsequently, we track the state under the time evolution operator $U(t) =\exp(-iHt)$, which is digitized by a second-order Trotter expansion~\cite{Haghshenas2026},
\begin{equation}
    U(\Delta t) \approx e^{-i H_{f} \Delta t/2} e^{-i H_{ZZ} \Delta t} e^{-i H_{f} \Delta t/2}, \label{eq:trotter}
\end{equation}
where $H_f$ includes the single-spin fields and $H_{ZZ}$ the antiferromagnetic interactions. We evolve with a time step of $\Delta t = 0.4/J$.
In the time evolved state, we measure the distance between the monopoles, both in the deconfined case $h_z = 0$ and in the confined case $h_z = 2J$, with a transverse field $h_x = 0.4J$ inducing monopole dynamics and virtual monopole pairs [see Fig.~\ref{fig:setup}(e) and Methods Sec.~\ref{sec:expt}].
The distance is computed for each shot by a matching algorithm that attempts to remove monopole pairs induced by quantum fluctuations or noise (see Methods Sec.~\ref{sec:data}), and then averaged over shots. After an early-time regime where the distance between the monopoles increases quadratically in time, the dynamics in these two cases differ markedly: In the deconfined case, the separation grows linearly before saturating due to the finite system size. By contrast, in the confined case, the particles remain close to each other and undergo an oscillating motion due to the flux line tension. Typical late time configurations are shown in Fig.~\ref{fig:setup}~(f,g). These results agree with an effective two-monopole model [see Supplemental Material Sec.~\ref{sec:eff_two_monopole}] and with \threeD{} Matrix Product State (MPS) simulation [see Fig.~\ref{fig:setup} (e) and Methods Sec.~\ref{sec:MPS}].

The monopole pair dynamics unveils properties of the phase diagram of the Hamiltonian (\ref{eq:Hamiltonian}). We initialize the dynamics with states that describe thermal states in the large-$J$ limit, in which the ice rule is strictly enforced. We first set the confining field to zero, $h_z = 0$, indicated by (1) in the phase diagram Fig.~\ref{fig:phase_diagram}(a). The initial  state is then a uniform mixture of all spin ice states without coherences, as they are of equal energy with respect to the dominant Ising interactions. This is a classical $U(1)$ spin liquid, where the monopoles are deconfined~\cite{Castelnovo2008}. We probe the deconfinement by tracking the distance of a locally created monopole pair on top of a uniform ensemble of ice states. They quickly separate and saturate to the finite-size limit, as is shown by the turquoise data in Fig.~\ref{fig:phase_diagram}(b).

\begin{figure*}[!!t]
\centering
\includegraphics[width=1.9\columnwidth]{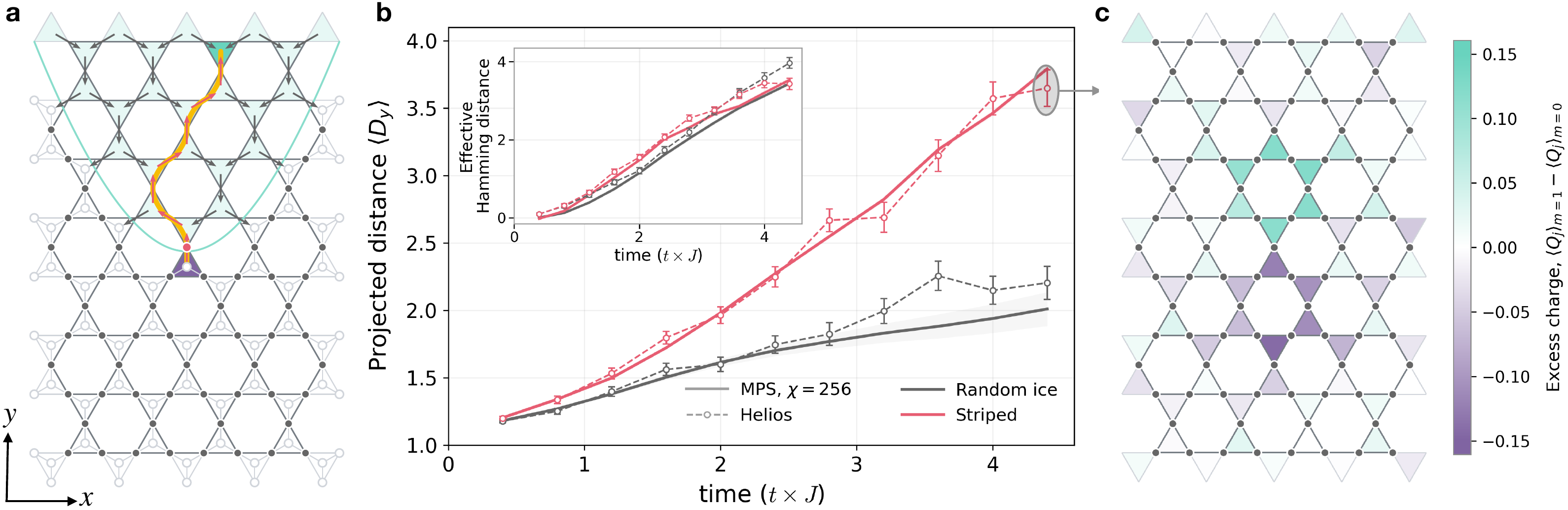}
\caption{{\bf Kinetically constrained monopole dynamics.}
(a) We access longer length scales in a quasi-2D slab of the pyrochlore lattice with open boundary conditions.  The slab contains 193 vertices, but to leading order in $h_x$ monopole dynamics is described by an effective model on a 95 vertex kagome lattice (dark vertices). We follow the dynamics of a monopole pair inserted in the middle of the lattice from both a random ice state and the ordered stripe state shown in (a), in both cases without a confining field ($h_z=0$). (b) Deconfinement is apparent from either background state as ballistic growth of the string length, here measured by the growth of Hamming distance from the initial state (inset). However, the spatial separation of the monopoles depends strongly on the background, with only the stripe state supporting ballistic separation in the $y$ direction. (c) At late times the biased dynamics from the striped state leads to a strongly dipolar charge distribution in real space.
\label{fig:kagome_dynamics}}
\end{figure*}

When lowering the temperature, $T \rightarrow 0$, the state eventually enters a quantum spin liquid regime as the classical ground state degeneracy between the ice states is lifted by a ring-exchange term appearing at sixth-order from the transverse field~\cite{Hermele2004, Rocher2016}. This phase is described by a compact $U(1)$ gauge theory resembling quantum electrodynamics, which also features gapped electric charges of the dual electric field $\mathbf E$ and gapless photonic excitations besides the monopoles~\cite{Hermele2004}. However, due to the small energy scale $\propto h_x^6$, these additional degrees of freedom are already fully excited in our classical mixture.

The longitudinal field $h_z$ overtakes the ring-exchange term $\propto h_x^6$ already at very low values. Above a critical $h_z^c$, the low-temperature phase orders into the striped state [point (2) in Fig.\,\ref{fig:phase_diagram}(a)]; also see Fig.\,\ref{fig:setup}(b,c) for a graphical depiction of this state. Every other spin ice state has an energy cost of at least $\sim h_z L$ where $L$ is the linear system size, as no local re-arrangement of spins in the striped state can fulfill the ice rule everywhere. Rather, a string of flipped qubits has to wrap around the entire system and close again to provide another valid ice state. The energy penalty on flux lines  confines monopole excitations created on top of the striped state, which cannot move apart from each other [red in Fig.\,\ref{fig:phase_diagram}(b), taken at $h_z = 1.25J$].

The entropy of a single string of flips wrapping around the periodic direction grows $ \propto L$, as does its energy. Below a critical $T_c \propto h_z$, the energy penalty of such a string outweighs this entropic factor and the striped state is the only state in the thermal ensemble of a thermodynamically large system. At a critical $T_c$, the entropy dominates and the free energy of such a string changes sign. The system undergoes a Kasteleyn transition in which other ice states become relevant in the thermal ensemble~\cite{jaubert_three-dimensional_2008, powell_classical2008, Kasteleyn1963} where it enters again the classical spin liquid phase [corresponding to point (3) in Fig.\,\ref{fig:phase_diagram}(a)]. On these different ice states, there are paths along which the monopoles can move near-resonantly [see Fig.\,\ref{fig:phase_diagram}(c)], allowing them to separate. When studying the time evolution of the monopole distance at $h_z = 1.25J$ on background states sampled from the infinite-temperature distribution of ice states, we indeed observe an increase of distance, albeit reduced compared to the $h_z = 0$ case (orange). MPS simulations confirm that the monopole distance continues to increase at later times (not shown).

The underlying physics of the Kasteleyn transition can also be understood in terms of the kinematic constraints imposed on the monopoles by the background state. The impact of these constraints is best observed at longer length scales, which we access using a quasi-2D slab geometry of a single kagome plane in the 3D pyrochlore lattice [together with the out-of-plane qubits of tetrahedra having faces in that plane, see Fig.~\ref{fig:kagome_dynamics}(a)].
By flipping the central qubit within an ice state we again create a pair of magnetic monopoles, which we chose to be oriented in the $y$ direction. To leading order in the transverse field, only qubits on vertices in the bulk of the kagome plane can be resonantly flipped, while qubits on the out-of-plane and edge vertices cannot. At this order in $h_x$ the monopole dynamics is described by an Ising model on the kagome lattice, letting us simulate this large (193 vertex) slab using 95 qubits. The out-of-plane vertices only enter the dynamics as initial-state dependent chemical potentials inherited from the Ising couplings to them.

For $h_z=0$ there is no flux-string tension, and the injected monopoles are deconfined regardless of the background ice state they are created from. To confirm this expectation, 
we measure the averaged Hamming distance from the initial state with one monopole pair inserted, obtained from the processed measurements where the trajectory of the monopoles has been identified. Interpreting every state in the computational basis as a bit string, the Hamming distance counts at how many positions such a state differs from the initial bit string, and is closely related to the length of the flux line connecting the inserted monopole pair. We measure the time dependence of this quantity starting from the striped state and from an ensemble of random ice states. We observe that the Hamming distance grows roughly linearly for monopoles injected within the striped state (red) as well as an ensemble of random ice states (black), consistent with deconfined motion in the absence of a string tension [inset of Fig.~\ref{fig:kagome_dynamics}]. 
\begin{figure*}[!!t]
\centering
\includegraphics[width=2.04\columnwidth]{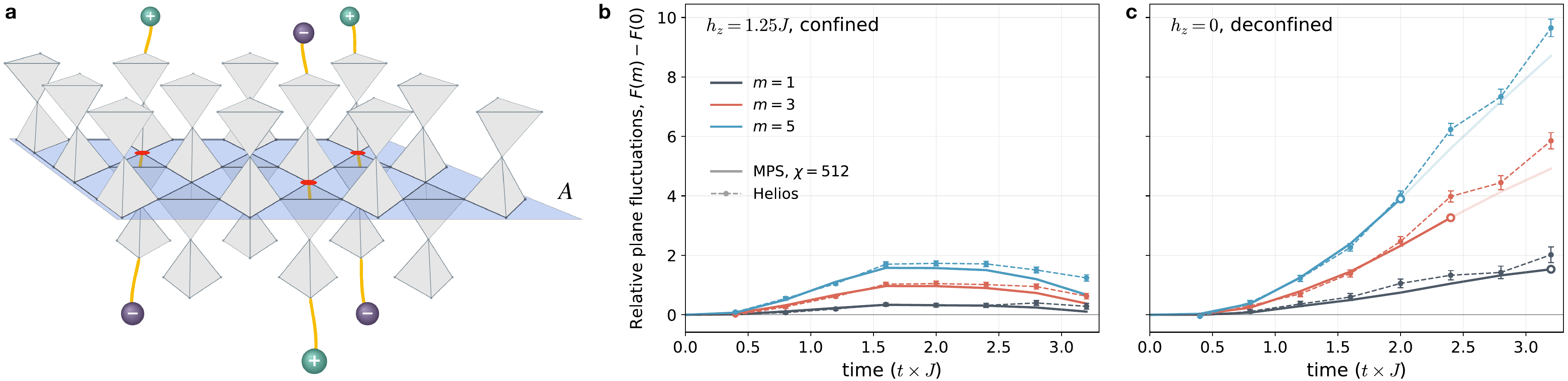}
\caption{{\bf Detecting deconfined magnetic monopoles.} (a) We simulate an analogue of a famous Stanford experiment~\cite{Cabrera1982} designed to detect fundamental monopoles by the induced current in a superconducting coil, which effectively counts how many magnetic flux lines pierce the region bounded by the coil. We start by inserting a variable number of monopole pairs ($m$) in random locations. When one member of a pair passes across a chosen 2D plane $A$ (blue), the connecting flux line punctures the plane resulting in a change of total flux $\Phi_A$.  (b) In the confined phase, the monopoles can only cross the plane in pairs and the variance $F(m)$ of $\Phi_A$ is small. Here we show the relative flux variance with and without monopole insertion, $F(m)-F(0)$, to subtract off the effect of virtual and noise-induced pair production. (c) In the deconfined phase the flux variance is observed to grow with time, and is proportional to the number of inserted monopole pairs. The quantum dynamics is in good agreement with MPS simulations, which at the bond dimension used ($\chi=512$) retain $>80\%$ accuracy up to the threshold times indicated as open circles (beyond which the lighter simulation lines may not be well converged).
\label{fig:stanford_expt}}
\end{figure*}

Nevertheless, the monopoles' spatial motion is strongly influenced by the spin texture into which they are inserted. 
To illustrate this dependence, we plot the $y$-direction displacement of the injected monopole pair, $\langle D_y \rangle$, as a function of time [main panel Fig.\,\ref{fig:kagome_dynamics}(b)].
The distance $\langle D_y\rangle $ grows much faster (consistent with ballistic motion) when the monopoles are injected into the low-temperature striped background (red data) than into the infinite temperature random ice background (black data).
This behavior can be understood by considering a classical random walk of the monopoles. 
For a random ice state the monopoles can move in arbitrary directions on the lattice, resulting in a sub-linear in time growth of $\<D_y\>$ (that is potentially sub-diffusive due to the local constraints~\cite{Chakraborty2025}). 
By contrast, for the striped state the upper positively charged monopole can only move against background flux lines defined by the arrows, and, hence, it can depart any downward facing triangle only in one of two directions that both increase $\langle D_y\rangle$ [Fig.\,\ref{fig:kagome_dynamics}(a)].
This constrained walk of $D_y$ occurs on a bifurcating tree, and is biased in the sense that there are more directions to hop towards the branching direction of the tree, ultimately generating the observed ballistic (linear-in-time) growth of $\langle D_y\rangle$.
The directionally biased dynamics from the stripe state can also be directly visualized in the charge $\langle Q_a\rangle$ distribution at late times. Subtracting off the corresponding expectation values of the time-evolved zero-monopole state, a strongly dipolar charge distribution emerges which continues to grow as the deconfined monopoles depart from each other along the $y$-direction [Fig.~\ref{fig:kagome_dynamics}(c)].

The confinement or deconfinement of emergent monopoles can be clearly distinguished by an adaptation of the Stanford monopole experiment~\cite{Cabrera1982}, which searched for cosmic magnetic monopoles through the persistent current they would induce when passing through a superconducting loop.
On our trapped-ion processor, we adopt this idea to probe the emergent $U(1)$ gauge charge of the monopoles [Fig.~\ref{fig:stanford_expt}(a)]. We choose a plane $A$ of the lattice, which serves as the analogue of the area enclosed by the loop, 
and measure the total flux $\Phi_A = \sum_{j\in A}s_jZ_j$ through a plane $A$ of the lattice (playing a role analogous to the flux through the superconducting loop).
Here $s_j=\pm 1$ encode the orientation of the flux-string relative to the spin- and $A$-surface- orientation.
Specifically, we then create $m$ monopole pairs on randomly chosen sites in the system and study the
temporal growth of fluctuations in flux-density:
$F(m) = \overline{\<\(\Phi_A(t)-\Phi_A(0)]\)^2\>}$, where the quantum expectation value is taken in a state with $m$ injected monopole pairs and $\overline{(\dots)}$ indicates averaging over their insertion positions.
To isolate the contributions from injected monopoles, we subtract off the background value $F(0)$ for the initial state without monopoles.
For the confined case, $h_z = 1.25J$, the relative plane fluctuations $F(m) - F(0)$ remain comparatively small [Fig.~\ref{fig:stanford_expt}(b)].  Due to the tension on the flux line connecting them, the pairwise created monopoles move as a tightly bound dipole and can cross the plane only together, leading to small variations of total magnetic flux in the plane. By contrast, in the absence of the confining potential, $h_z = 0$, the monopoles move independently, leading at late times to a charge variance across the plane  that is proportional to the number of injected monopoles. Hence, the plane fluctuations $F(m)-F(0)$ grow in time and are proportional to the number of monopole pairs in the initial state [Fig.~\ref{fig:stanford_expt}(c)].

In this work, we have studied monopole dynamics in three-dimensional spin ice on a quantum processor. Our results highlight how a $U(1)$ lattice gauge theory can emerge in a quantum many-body system without a direct implementation of fundamental gauge degrees of freedom. A next step is to prepare coherent superpositions of spin-ice states and thereby realize the $U(1)$ quantum spin liquid~\cite{Hermele2004}.
It would then be interesting to detect the emergent photon spectroscopically~\cite{Benton2012} and to determine the fine-structure constant of the $U(1)$ gauge theory in a controlled way~\cite{Pace2021}. Our work demonstrates the potential for quantum computers to explore phenomena of fundamental physics that may be challenging to access in traditional experiments.

\textit{Note on related work.} During the preparation of this manuscript, we became aware of a study on spinon dynamics in a two-dimensional $U(1)$ LGT from a striped initial state on a Rydberg quantum simulator~\cite{Tsui2026}. 

\section{Methods}

\subsection{Quantum hardware and data acquisition \label{sec:expt}}

In our experiments on the Helios quantum computer, we perform circuit-level error mitigation as done in Ref.~\onlinecite{Haghshenas2026}, with minor modifications. The quantum circuits we study here [see Eq.~\eqref{eq:trotter}] have six layers of two-qubit $U_{ZZ}(\theta)=e^{-i\theta Z\otimes Z/2}$ gates in each Trotter step. We perform circuit-level dynamical decoupling (DD) by applying $X$ gates to all qubits every two gate layers, i.e., three times in a Trotter step, on every odd gate layer. When an odd number of Trotter steps are run, we perform an extra layer of $X$ gates at the end of the circuit to ensure that the DD pulses do not change the logical circuit. This partially cancels coherent $Z$ dephasing errors. We use pseudo Pauli twirling \cite{Santos2024}, which involves inserting pairs of random Paulis that leave the logical circuit unchanged, around every two gate layers so that the random Paulis lie on even gate layers, i.e., are staggered relative to the dynamical decoupling pulses. This makes coherent errors accumulated during these two gate layers, from single- and two-qubit gates and memory errors and dephasing left uncanceled by DD, incoherent. Note that pseudo Pauli twirling differs from standard Pauli twirling, which can only be applied to Clifford gates, in that it can be applied to non-Clifford gates as long as the Pauli-conjugated gates can be natively realized on the quantum computer (e.g., $PU_{ZZ}(\theta)P=U_{ZZ}(-\theta)$ for Pauli $P$ that anticommutes with $ZZ$ can be implemented as a single native two-qubit gate on Helios). Like in Ref.~\onlinecite{Haghshenas2026}, we carefully merge neighboring single-qubit gates and alternate the phases of these gates to cancel any coherent overrotation errors on them. We also use the native leakage detection measurement functionality on Helios \cite{Ransford2026} to detect whether any qubits have leaked at the end of each circuit. We do not perform zero-noise extrapolation in these experiments. Importantly, our circuits were implemented using the Guppy quantum programming language \cite{Koch2024}, which allows for shot-level classical logic and randomization that we used for our pseudo twirling and initial state averaging.

For most of our experiments, we use Guppy functionality to perform per-shot averaging over different initial states. For pyrochlore lattice experiments with spin flips inserted to create monopole pairs, each shot uses different random spin flip locations. In the pyrochlore experiments shown in \fref{fig:stanford_expt} that contained $m > 1$ inserted spin flips, the random spin flip locations are chosen to not be nearest-neighbor so that they always create $2m$ monopoles. The kagome lattice experiments shown in \fref{fig:kagome_dynamics} always insert the spin flip at the center lattice site. For all kagome and pyrochlore lattice experiments with random ice states, we choose a different random ice-rule-satisfying initial state in each shot using a look-up table in Guppy. The look-up tables entries are filled in pre-processing using a classical Markov chain Monte Carlo algorithm that ergodically explores the classical spin configurations of allowed ice states. 

All pyrochlore (kagome) lattice Helios experiments performed final measurements in the $Z$-basis and obtained 500 (200) shots per time point.

\subsection{Experimental data processing \label{sec:data}}

In the pyrochlore and kagome lattice simulations shown in Figs.~\ref{fig:setup},\ref{fig:phase_diagram},\ref{fig:kagome_dynamics}, distance metrics (including both Hamming distance and graph distance) are intrinsically ambiguous due to vacuum fluctuations (virtual monopole-antimonopole pair creation) at finite $h_x/J$~\cite{Cochran2025}. We use a classical algorithm to determine the final location of the injected monopoles and compute the relevant observables. This algorithm, described in detail in the supplement, Sec.~\ref{sec:monopole_paths}, attempts to identify the final locations on the lattice of the pair of monopoles inserted in the initial state. It does so by looking for each shot at the $Z$-basis snapshot measured at the final time and comparing that to the initial time $Z$-basis snapshot. Any flipped bits starting from an initial monopole can roughly be interpreted as the path the monopole took during the dynamics (assuming its path did not intersect with other virtual or error-induced monopole pairs during the dynamics). Our algorithm finds the path from the original to final monopole locations (for both the positive and negative inserted monopoles) that was best explained by the bit flip pattern. The endpoints of this algorithmically discovered path correspond to the final monopole locations which are used to compute observables like the monopole distance, which is the graph distance on the lattice between the final monopole locations.

To mitigate leakage errors, we perform a variant of leakage error post-selection using the leakage measurement results at the end of our circuits. In experiments with a single spin flip inserted in the initial state, we discard all shots which contain a leakage detection event within a graph distance of $r=2$ of the flipped spin. This removes much of the influence of the leakage errors on the monopole dynamics centered at the spin flip without incurring as much post-selection overhead as standard post-selection over errors occurring anywhere in the lattice.

The plane magnetization fluctuation shown in \fref{fig:stanford_expt} is defined as an average over parallel planes and initial states:
\begin{align}
  F =  \frac{1}{N_\mathrm{planes}}\sum_{A=1}^{N_\mathrm{planes}}
   \mathbb{E}_{s} \bra{\psi_s} \left[Z_A(t)-Z_A(0) \right]^2 \ket{\psi_s}, \label{eq:plane_fluctuation}
\end{align}
where $N_\mathrm{planes}$ is the number of parallel planes used, $\mathbb{E}_{s}[\cdots]$ is an average over initial bitstring states $\ket{\psi_s}$ (which include spin flips), and $Z_{A}(t)$ is the Heisenberg-picture time-evolved plane magnetization operator $Z_A=\sum_{i \in A} Z_i$. The planes used were the $N_\mathrm{planes}=12$ parallel planes on the $2 \times 3 \times 4$ periodic pyrochlore lattice with normal vectors pointing along $(100)$.

 All experimental error bars shown are standard errors of the mean (SEM) obtained by bootstrap resampling observables computed with the post-processing methods discussed above, using $2{,}000$ bootstrap resamples. For the charge distribution (\fref{fig:kagome_dynamics}c) and the relative plane fluctuations (\fref{fig:stanford_expt}b,c), error bars on the difference of observables computed from data sets containing different inserted monopole numbers are obtained by combining the error bars of both datasets in quadrature.

\subsection{Numerical simulations \label{sec:MPS}}

We use the QUIMB library \cite{Gray2018} to evolve each initial $Z$-basis product state as a matrix product state (MPS) under the same second-order Trotter circuit as on Helios, with $J\Delta t=0.4$. In the simulation, we apply each two-qubit gate as a matrix product operator (MPO) to the MPS and compress the resulting MPS state using \texttt{tensor\_network\_1d\_compress} in QUIMB~\cite{Gray2018} with \texttt{method="direct"}, \texttt{cutoff=1e-10}, and \texttt{max\_bond}$=\chi$ for $\chi=256,512$.  For all kagome lattice simulations we consider, the results are well converged at these bond dimensions at time $Jt=4.4$. For the pyrochlore lattice simulations, the striped state and confined $|h_z| > 0$ simulations are well converged, while simulations initialized with random ice states or in the deconfined regime $h_z=0$ are not fully converged at the final times [see supplement Sec.~\ref{sec:mps_sims} for details]. At each time and bond dimension, we draw $5{,}000$ $Z$-basis samples for 20 different random initial states and average the observables over those samples.

\section*{Acknowledgments}
We acknowledge the entire Quantinuum team for their many contributions towards successful operation of the Helios quantum computer. We acknowledge support from the Deutsche Forschungsgemeinschaft (DFG, German Research Foundation) under Germany’s Excellence Strategy--EXC--2111--390814868, TRR 360 – 492547816 and DFG grants No. KN1254/1-2, KN1254/2-1, the European Union (grant agreement No 101169765), as well as the Munich Quantum Valley, which is supported by the Bavarian state government with funds from the Hightech Agenda Bayern Plus.

\clearpage

\section*{Supplemental Material}

\setcounter{figure}{0}
\setcounter{equation}{0}
\setcounter{section}{0}
\renewcommand{\thefigure}{S\arabic{figure}}
\renewcommand{\theequation}{S\arabic{equation}}
\renewcommand{\thesection}{S\arabic{section}}

\section{Identifying paths of monopole pairs} \label{sec:monopole_paths}

In our experiments and numerical simulations, we study how monopoles intentionally inserted into our initial state move to new positions at later times. This analysis is complicated by the absence of perfect monopole number conservation during the dynamics: Virtual monopole pairs arising from quantum fluctuations, as well as monopole pairs inserted by hardware noise, can appear as time evolves. Virtual monopole pairs are created and annihilated on short time scales and stay closely bound. In contrast, noise-induced monopole pairs can spread just like the intentionally inserted monopoles. If there are many monopole pairs, the monopole positions at the initial and final times of the dynamics do not unambiguously specify which monopoles correspond to the originally inserted ones. Nonetheless, in our experiments, we are in a regime where the monopole density remains low throughout the dynamics, which allows us to extract reasonable predictions for the paths taken by the inserted monopoles. Here we present a simple algorithm that we use to find these monopole paths, which we use to produce the monopole distance calculations presented in the main text.

In our quantum simulations, we start our dynamics with a product state in the $Z$ basis specified as a bitstring $b_0$ that is an ice-rule satisfying state (such as the striped state or a random ice state) with a single spin flipped. For the data in \fref{fig:stanford_expt} we sometimes inserted multiple spin flips, though in those cases we do not extract monopole pair distances. This single spin flip violates the ice rule and causes a positive $+1$ charge monopole to appear at the tetrahedron position $p_0$ and a negative $-1$ charge monopole to appear at the neighboring position $n_0$. We end our dynamics with a measurement in the $Z$ basis specified by the bitstring $b$, which will in general be an ice-rule violating state with multiple positive and negative monopoles at positions $p_i,n_i$ for $i=1,\ldots,K$. When there is a total monopole charge of $\pm 2$ at a position, we interpret that as two $\pm 1$ charged monopoles. There cannot be more than two monopoles in a single tetrahedron, and with periodic boundary conditions there always must be the same number of positive and negative monopoles (even accounting for noise).

\begin{figure}[!!t]
\centering
\includegraphics[width=\columnwidth]{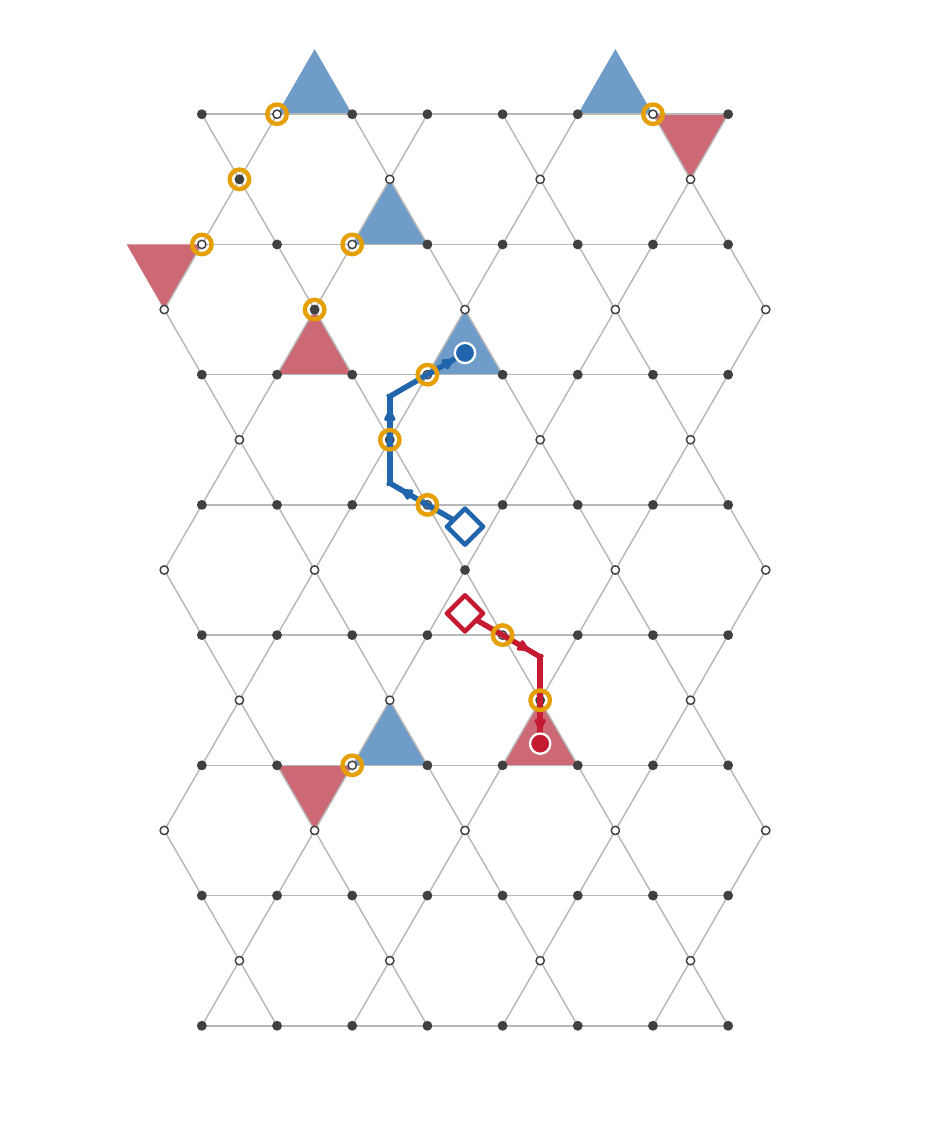}
\caption{{\bf Identifying monopole paths.} An example of a bitstring $b$ obtained from a kagome plane monopole experiment measurement on the Helios quantum computer. The positive (negative) charge monopole locations are shaded blue (red). The black and white circles correspond to up and down spins. The orange circled sites correspond to sites where spins are flipped relative to the initial state bitstring $b_0$. The paths $\gamma_+ : p_0 \rightarrow p_i$ and $\gamma_- : n_0 \rightarrow n_j$ found by our path finding algorithm are shown with a trail of blue and red arrows, respectively, with the originally inserted monopole positions marked with diamonds.
\label{fig:monopole_paths}}
\end{figure}

Our monopole path finding algorithm takes as input $(b_0,p_0,n_0)$ and $(b,\{p_i\}_{i=1}^K,\{n_j\}_{j=1}^K)$ and produces as output the positive and negative monopole paths $\gamma_+$ and $\gamma_-$ of the initial $p_0$ and $n_0$ to the location of one of the final $p_i$ and $n_j$ (see \fref{fig:monopole_paths}). Note that in this algorithm, the locations and paths are defined on the dual lattice, which for a pyrochlore lattice is the diamond lattice and for the kagome lattice is the honeycomb lattice. The monopole locations, i.e., the centers of tetrahedra in the pyrochlore lattice and the centers of the triangles in the kagome lattice, are the vertices of the dual lattice. 

The first step of the algorithm is to compute the distances $d_+(p_0,p_i)$ of the inserted positive monopole $p_0$ from all possible final positive monopoles $p_i$ (and likewise $d_-(n_0, n_j)$ for the negative monopoles). It is important to remember that when monopoles move they leave behind a path of spin flips relative to the initial configuration. The distance measure we use is therefore not a simple lattice distance but rather a measure that takes into account the pattern of spin-flips that have occurred between bitstrings $b_0$ and $b$. In particular, suppose we have an edge on the dual lattice $e=(u,v)$ and let $\Delta Q_u^{(e)}=-\Delta Q_v^{(e)}=\pm 1$ be the possible changes in monopole charges at positions $u,v$ caused by flipping the spin $e$ (the dual lattice edge $e$ corresponds to a site in the original lattice) in the original bitstring $b_0$. Then we define the directed weights
\begin{align}
w_s(u,v) = 
\begin{cases}
0, & b_e \neq (b_0)_e \, \mathrm{and} \, (\Delta Q_u^{(e)}, \Delta Q_v^{(e)}) = (-s, +s) \\
1, & \mathrm{otherwise,}\\
\end{cases}
\end{align}
which assigns a penalty of $0$ to an edge on the dual lattice if a spin-flip has occurred on that edge that supports the directed motion of the charge $s \in \{+1,-1\}$ monopole from vertex $u$ to $v$ and $1$ otherwise. Using these weights, we define the $s$-charge directed path cost between vertices $u$ and $v$ as the minimal total weight among all paths
\begin{align}
d_s(u,v) = \min_{\gamma : u \rightarrow v} \sum_{(x \rightarrow y) \in \gamma} w_s(x,y). \label{eq:signed_monopole_distance}
\end{align}
The optimal path $\gamma_s$ can be found efficiently with a shortest path finding algorithm that can handle directed weighted edges with nonnegative weights, such as Dijkstra's algorithm. Intuitively, a directed path $\gamma_+: p_0 \rightarrow p_i$ connects the original $p_0$ positive monopole to the final $p_i$ positive monopole along a path in the dual lattice that minimizes the number of steps of the positive monopole that are unexplained by the spin flip pattern in bitstring $b$ relative to $b_0$. However, note that monopole paths that cross flip a spin twice, which we do not account for in the design of our algorithm. We essentially assume that such crossings are rare, because the monopole density is low, and that the true paths taken by monopoles are approximated well by the paths of the spin flips.

The second step of the algorithm is to choose the final monopole positions $(p_i,n_j)$ that minimizes $d_+(p_0,p_i)+d_-(n_0,n_j)$ as our best guess for the final positions of the inserted monopoles $(p_0, n_0)$. There can be ties for the final monopole positions that minimize this objective. In that case, we consider all such tied monopole paths and average observables over them.

In the main text, the monopole distance we report in figures is the graph distance $D(p_i,n_j)$ on the dual lattice between the assigned $(p_i,n_j)$ monopoles found by our heuristic path finding algorithm described above. It is a shot-averaged quantity, with $Z$-basis bitstrings either supplied by measurements from the Helios quantum computer or by sampling from a matrix product state. If a shot $b$ has no monopoles, then that shot is assigned a monopole distance of zero.

\section{Matrix product state simulations} \label{sec:mps_sims}

\begin{figure}[!!t]
\centering
\includegraphics[width=\columnwidth]{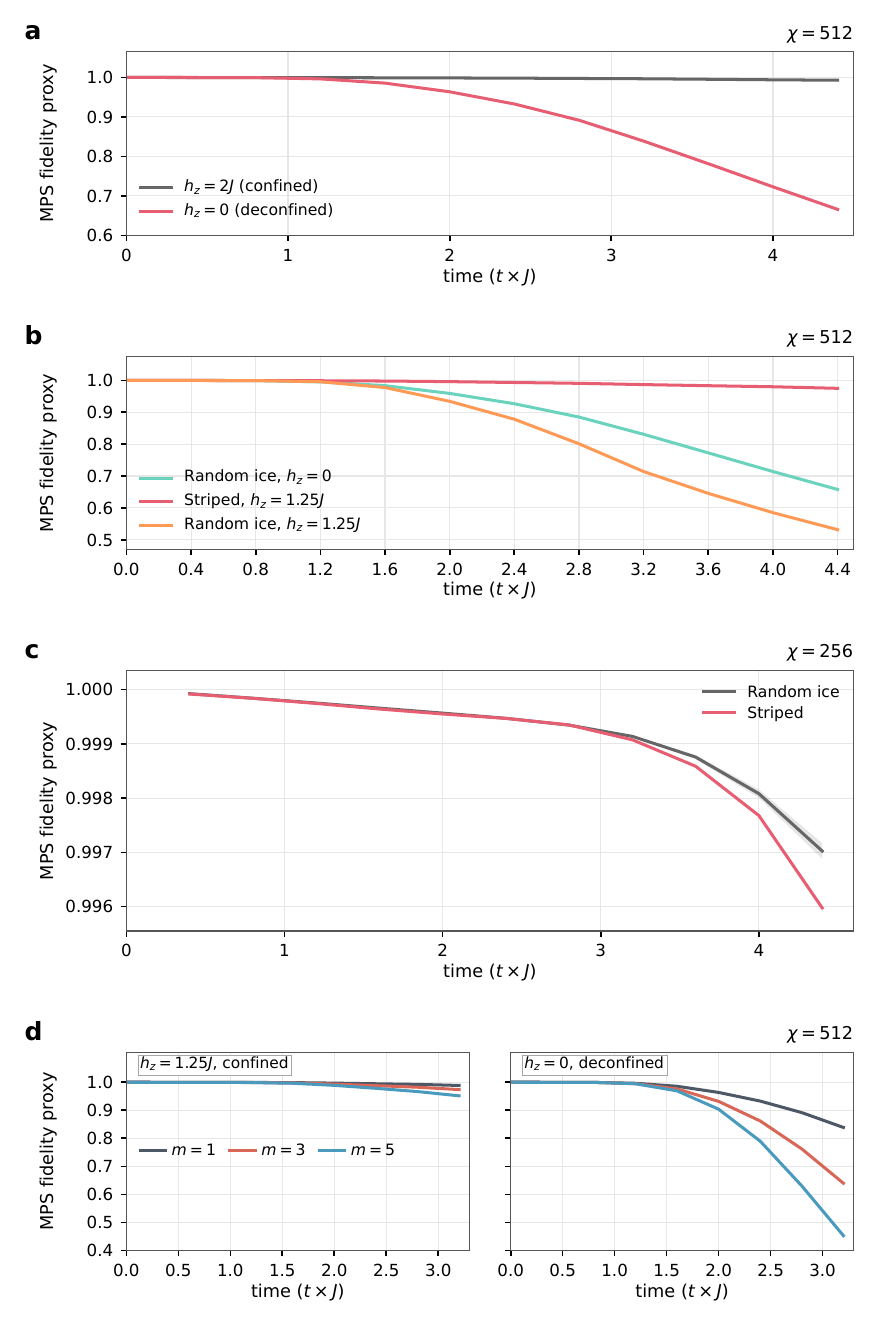}
\caption{\textbf{Matrix product state fidelity versus time}. Results for ({a}) the pyrochlore ordered state evolving with $h_z=0,2J$ shown in \fref{fig:setup} ({e}); ({b}) the three pyrochlore phase diagram points shown in \fref{fig:phase_diagram} ({b}); ({c}) the kagome lattice simulations shown in \fref{fig:kagome_dynamics} ({b}); and ({d}) the pyrochlore plane fluctuations simulations shown in \fref{fig:stanford_expt} ({b}),({c}).
\label{fig:mps_fidelity}}
\end{figure}

To compare with our experimental results we performed matrix product state (MPS) simulations of our quantum circuits using QUIMB \cite{Gray2018}, as described in the Methods section. Here we provide additional details about the convergence of the MPS results. Define the MPS fidelity proxy as $F=\prod_{k=1}^K f_k$ where $f_k=\min\left(1,\|\tilde{\phi}_k\|_F^2/\|\phi_k\|_F^2\right)$ is a measure of the compression error after applying gate $1 \leq k \leq K$ with $\ket{\phi_k}$ the exact MPS after applying the gate and $\ket{\tilde{\phi}_k}$ the (unnormalized) compressed MPS. It provides a useful measure of simulation accuracy, with $F$ values near $1$ as good evidence of a converged MPS simulation. \fref{fig:mps_fidelity} shows the MPS fidelity obtained for the MPS simulations shown in the main text.

\section{Effective two-monopole model}
\label{sec:eff_two_monopole}
For $h_x \ll J$, we can describe the dynamics of a monopole pair created by a spin flip with an effective Hamiltonian, that describes the hopping of two created monopoles and conserves the number of monopole pairs $m = 1$. As there are no vacuum fluctuations in this approximation, we can use it to probe their influence on distance observables, and further assess the effectiveness of the identification protocol described in Sec.~\ref{sec:monopole_paths}.
As discussed in the main text, we define the charge $Q_a=\tfrac{\eta_a}{2}\sum_{i\in a}Z_i$ for tetrahedron $a$, where $\eta_a = \pm 1$ is a sublattice-dependent sign. The Ising
term of the Hamiltonian can be expressed as $J\sum_{\langle ij\rangle} Z_iZ_j = 2J\sum_a Q_a^2+\text{const}$, i.e., a monopole ($Q_a=\pm1$) costs energy $2J$.

To write the Hamiltonian in terms of monopole hopping operators, we follow
Refs.~\cite{Savary2012,Wan2012} and enlarge the Hilbert space with an integer field
$Q_a \in \mathbb{Z}$ on the lattice sites of the dual diamond lattice describing the centers of the tetrahedra. This field tracks the number of monopoles in the tetrahedron $a$. We further introduce the conjugate compact phase $\varphi_a$, with $[\varphi_a,Q_a]=i$, and charge raising/lowering operators $\Phi^{(\dagger)}_a=e^{\pm i\varphi_a}$ for $Q_a$. The physical subspace is selected by a projector $P_{G}$ onto the Gauss law $Q_a=\tfrac{\eta_a}{2}\sum_{i\in a}Z_i$. In this subspace, we replace the operator raising the spin on site $i$, $\sigma^+_i=(X_i + Z_iX_i)/2$, with the operator which also changes the monopole fields in the appropriate way, $\sigma^+_i\to\Phi^\dagger_a\Phi_b\,\sigma^+_i$, where $a$ and $b$ are the tetrahedra adjacent to $i$, which we write in short hand notation as $i \in \langle ab\rangle$. We likewise replace the spin lowering operator $\sigma^-_i=(X_i - Z_iX_i)/2$ with $\sigma^-_i\to\Phi_a\Phi^\dagger_b\,\sigma^-_i$.

We now project the Hamiltonian in Eq.~\eqref{eq:Hamiltonian} onto the two-monopole sector $\mathcal{H}_{m=1}$, in which $Q_a=0$ for all tetrahedra except exactly two carrying $Q=\pm1$. To first order, up to a constant energy shift, this yields a hopping Hamiltonian of the form 
\begin{equation}
  H_{\rm eff}
  = h_x\sum_{i, i \in\langle ab\rangle}\mathcal{P}\left(\Phi^\dagger_a\sigma^+_i\Phi_b\,
  +\text{h.c.}\right)\mathcal{P}+ h_z\sum_i(\hat{x}\cdot\hat{z}_i)Z_i,
  \label{eq:Heff_two_monopole}
\end{equation}
with the projector $\mathcal{P}=P_{G}P_{m=1}$ enforcing both the gauge constraint and the number of monopole pairs $m = 1$.
For non-zero longitudinal field $h_z$ on top of the striped state, each
flipped spin costs
an energy of $2|h_z|/\sqrt{3}$, imbuing the flux string between the two monopoles with a tension. 

We can use this effective Hamiltonian to study the same initial state $\ket \psi = X_i \ket{b_0}$ as considered in Fig.~\ref{fig:setup}(e), i.e., the striped state $\ket {b_0}$ with a monopole pair created by a single spin flip $X_i$. The advantage of this approximation is that the two-monopole sector $\mathcal{H}_{m=1}$ is much smaller and sparsely connected, allowing us to study its time evolution via exact diagonalization. Concretely, we first numerically construct the $k$-order Krylov subspace $\mathcal{K}$ of this state for some value of $k$,
\begin{equation}
  \mathcal{K}=\operatorname{span}\left\{\ket \psi, H_{\rm eff}\ket\psi,\dots,
  H_{\rm eff}^{k-1}\ket\psi\right\}.
  \label{eq:krylov}
\end{equation}
This sector is spanned by all two-monopole configurations reachable from $\ket \psi$ through at most $k-1$ successive monopole hops. Then, we find the time-evolved state $\ket {\psi (t)} = e^{-iH_{\rm eff}t} \ket \psi$ via exact diagonalization in the subspace $\mathcal{K}$. For times $t J\lesssim 4.2$ which are accessible on the quantum device on a $2 \times 3 \times 4$ cluster, we find that the results are converged in $k$ already at moderate values of $k = 12$, with further Krylov extensions adding long-distance states which have little weight at the accessible times.

\begin{figure}[t]
\centering
\includegraphics[width=1.00\columnwidth]{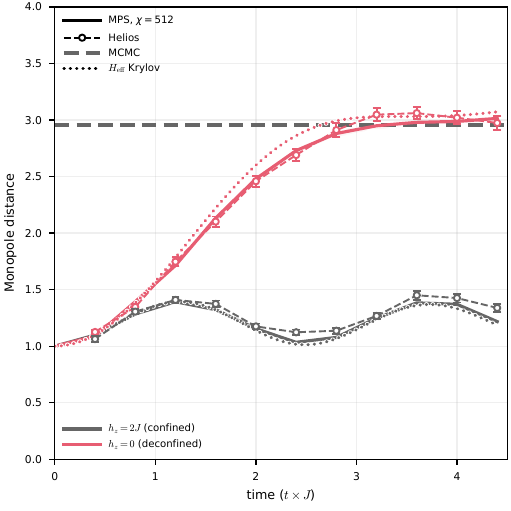}
\caption{
{\bf Effective two-monopole time evolution.} The time evolution of the monopole distance in a $2\times 3 \times 4$ cluster for a monopole pair created on top of the striped state at a transverse field of $h_x = 0.4J$, and a longitudinal field at $h_z = 0$ (deconfined monopoles, red) and $h_z = 2J$ (confined monopoles, grey). Helios data, MPS data and the late-time MCMC limit are taken from Fig.~\ref{fig:setup}(e), while the dotted lines show the results of time evolution with the effective two-monopole Hamiltonian $H_{\rm eff}$ in the Krylov subspace $\mathcal{K}$ of order $k = 16$. 
\label{fig:two_monopole_hamiltonian}}
\end{figure}

By definition, every $Z$ basis configuration $\ket c\in\mathcal{K}$ contains exactly one positive monopole
at a position $p_c$ and one negative monopole at a position $n_c$, which comprise the inserted monopole pair. The assignment step of the path-finding algorithm of
Sec.~\ref{sec:monopole_paths} is therefore unambiguous in this space, and we define the
mean monopole separation as
\begin{equation}
  D(t)=\sum_{\ket c\in\mathcal{K}}|\langle c|\psi(t)\rangle|^2\,D(p_c,n_c),
  \label{eq:D_krylov}
\end{equation}
where $D(p,n)$ is the graph distance on the dual diamond lattice. At early times, a perturbative expansion gives a quadratic increase
\begin{equation}
D(t) = 1+4(h_xt)^2+\mathcal{O}\big((h_xt)^4\big),
\label{eq:D_short}
\end{equation}
as observed also in Helios and MPS data. In Fig.~\ref{fig:two_monopole_hamiltonian}, we compare the result of the time evolution with the effective Hamiltonian $H_{\rm eff}$ in the Krylov subspace $\mathcal{K}$ of order $k = 16$ with Helios and MPS data from Fig.~\ref{fig:setup}(e), for a monopole pair on top of the striped state without confining field (red) and for $h_z = 2$ (gray). The monopole distance obtained in the effective model agrees well with the data from the main text, indicating that the time evolution in the full model can be interpreted as a two-monopole problem. Furthermore, this shows that the algorithm to identify the inserted monopoles in the presence of additional virtual monopole pairs and gate errors as described in Sec.~\ref{sec:monopole_paths} works, as the returned monopole distance closely aligns with the values obtained in the two-monopole model.

In the strongly confining limit, $\vert h_z \vert \gg h_x$, the high energy penalty due to string tension suppresses separation of the monopoles. They thus remain close to each other and do not move apart beyond a single hop (neglecting second-order processes which move the monopole bound state without increasing the distance).
The evolution of each monopole is then governed by the two-level problem
\begin{equation}
  H^{(2)}=\begin{pmatrix}0&\sqrt{2}\,h_x\\ \sqrt{2}\,h_x&2h_z/\sqrt{3}\end{pmatrix},
  \label{eq:two_level}
\end{equation}
where the two states are its initial position and the adjacent tetrahedron it accesses by a single spin flip. The pair evolves under $H^{(2)}\otimes I+I\otimes H^{(2)}$, which is the
strong-field limit of the flux-line dynamics of Ref.~\cite{Wan2012}.
Starting from the initial state $|0\rangle\otimes|0\rangle$, corresponding to $\ket \psi$ in this reduced Hilbert space, the distance can be expressed in a closed form as
\begin{equation}
  D_{\rm conf}(t)=1+\frac{16h_x^2}{\Omega^2}\sin^2\!\left(\frac{\Omega t}{2}\right),
  \qquad \Omega=2\sqrt{h_z^2/3+2h_x^2}.
  \label{eq:D_conf}
\end{equation}
The monopoles therefore undergo a breathing motion with frequency $\Omega$, as is seen in Helios and numerical data.
For the field values $h_x=0.4, h_z=2.0$, the oscillation
period predicted by Eq.~\eqref{eq:D_conf} is $T=2.44$, which agrees with the observed oscillation shown
in Fig.~\ref{fig:two_monopole_hamiltonian}.
\end{document}